\documentclass[11pt, letterpaper]{article}
\usepackage[letterpaper, margin=2.5cm]{geometry}
\usepackage{amsmath, amssymb, amsthm, booktabs, xcolor}

\usepackage[
  colorlinks=true,
  linkcolor=blue!60!black,   
  citecolor=green!50!black,  
  urlcolor=blue!70!black,    
  bookmarksnumbered=true     
]{hyperref}
\hypersetup{
  pdftitle={Note on Total FPT-Inapproximability of $k$-Clique},
  pdfsubject={parameterized complexity, hardness of approximation}
}

\newtheorem{theorem}{Theorem}
\newtheorem{lemma}{Lemma}

\newcommand{\cl}{\textsc{Clique}}
\newcommand{\mcl}{\textsc{Multicolored}}
\newcommand{\arx}[1]{\href{https://arxiv.org/abs/#1}{arXiv:#1}}
\newcommand{\coord}{\mathcal{I}}
\newcommand{\forms}{\mathcal{L}}

\newcommand\blfootnote[1]{%
  \begingroup
  \renewcommand\thefootnote{}\footnote{#1}%
  \addtocounter{footnote}{-1}%
  \endgroup
}

\title{\textbf{A Note on Total FPT-Inapproximability of $k$-Clique\\
from the $k$-Clique Hypothesis}\\[1.5ex]
{\normalfont\normalsize\itshape\color{black!75}
Dedicated to the long and thriving life of Karthik~C.\,S.}}

\author{Anyone with access to ChatGPT Astra~6.3\\[0.6ex]
{\normalfont\normalsize\itshape Edited by Bundit Laekhanukit\thanks{INSAIT,
Sofia University ``St.~Kliment Ohridski'', Sofia, Bulgaria.
\textbf{Email:} \href{mailto:bundit.laekhanukit@insait.ai}{\texttt{bundit.laekhanukit@insait.ai}}}}}

\date{\small Date: As soon as Astra~6.3 is out}

\begin{document}
\maketitle
\blfootnote{
\textbf{AI Disclosure.}
ChatGPT Astra~6.3 generated the preliminary version of this manuscript in
its entirety, and Gemini Neon subsequently polished the text. Behind the
scenes, Karthik~C.\,S. supplied the prompt that led to this note and tasked
the editor with writing it down. In fact, anyone with access to ChatGPT
Astra~6.3 can vibe it out in 15~minutes.
}

\begin{abstract}
This note presents a short proof of total fixed-parameter tractable (FPT) inapproximability for \cl{} assuming only the $k$-Clique Hypothesis, namely that no deterministic algorithm decides $k$-\cl{} on $n$-vertex graphs in time $n^{o(k)}$. Specifically, for every unbounded computable integer function $g$ satisfying $1 \le g(K) \le K$, we show that no deterministic algorithm running in time $F(K) N^{O(1)}$ can distinguish $N$-vertex graphs of clique number $K$ from those of clique number less than $g(K)$.

To establish this hardness, we construct a gap-producing reduction from \mcl{} $m$-\cl{} in two steps. First, inspired by coded caching, we design a linear-form storage scheme across $K$ vertex groups so that any sufficiently large subset of groups jointly recovers the vertex choices for every pair of input color classes. Second, we enforce global consistency among these groups by encoding input vertices as low-degree rational polynomials and checking their evaluations along edges. Finally, composing any hypothetical FPT gap algorithm with our reduction yields, for every integer $b \ge 2$, an exact $k$-\cl{} algorithm running in time $n^{O(k/b)}$; running these algorithms together with brute force in round-robin order and returning the first answer then produces a single uniform $n^{o(k)}$-time algorithm, thereby contradicting the $k$-Clique Hypothesis.
\end{abstract}

\section{Introduction and Main Result}

In the $k$-\cl{} problem, given an $n$-vertex graph $G$ and an integer $k$,
the goal is to decide whether $G$ contains a clique of size at least $k$. Ever
since appearing among Karp's 21 NP-complete problems~\cite{karp72}, \cl{}
has been a central problem in computer science. Beyond
classical complexity, the problem is also a
canonical $\mathrm{W}[1]$-complete problem in parameterized complexity, meaning that it is among the
hardest problems in the class $\mathrm{W}[1]$. Consequently, assuming
$\mathrm{FPT} \neq \mathrm{W}[1]$, no algorithm decides $k$-\cl{} in time
$T(k)\,n^{O(1)}$ for any computable function $T$. Even more strongly, no
known algorithm solves $k$-\cl{} in $n^{o(k)}$ time; this barrier motivates
the \emph{$k$-Clique Hypothesis}, which asserts that no deterministic
$n^{o(k)}$-time algorithm exists.\footnote{We distinguish this assumption
from the stronger fine-grained \emph{$k$-Clique Hypothesis} (sometimes
called the \emph{strong $k$-Clique Hypothesis}), which Abboud, Backurs, and
Vassilevska Williams~\cite{abv15} introduced to conjecture that detecting a
$k$-clique cannot beat the $n^{(\omega_{\mathrm{MM}}/3)k - o(1)}$
matrix-multiplication barrier (where $\omega_{\mathrm{MM}} \ge 2$ denotes
the matrix multiplication exponent). Notably, Vassilevska Williams and
Zamir~\cite{vwz26} recently disproved this stronger hypothesis by
presenting an $n^{(\omega_{\mathrm{MM}}/3 - c)k}$-time algorithm for all
sufficiently large $k$ and an absolute constant $c > 0$ independent of
$\omega_{\mathrm{MM}}$ and $k$. Crucially, however, their algorithm still
runs in $n^{\Omega(k)}$ time, leaving the weaker $n^{o(k)}$ hypothesis used
in this note intact.}

A natural next step extends this intractability to approximation, yielding
the \emph{Downey--Fellows conjecture} on the total FPT-inapproximability of
$k$-\cl{}~\cite{df13}:

\begin{quote}
For every unbounded computable integer function $g$ with
$1 \le g(K) \le K$, no deterministic algorithm running in time
$F(K) N^{O(1)}$ can distinguish $N$-vertex graphs of clique
number $K$ from those of clique number less than $g(K)$.
\end{quote}

Chalermsook et al.~\cite{gap} previously resolved this conjecture under the
Gap Exponential-Time Hypothesis (Gap-ETH). However, the independent discovery
of subexponential-time algorithms for $k$-SAT by Anthropic~\cite{cla26} and
OpenAI~\cite{ope26} simultaneously invalidates both ETH and Gap-ETH.

To rescue the conjecture from this collapse, we prove in this note that no
deterministic FPT algorithm can guarantee an unbounded clique size unless
exact $k$-\cl{} admits a deterministic $n^{o(k)}$-time algorithm. Ironically,
ChatGPT Astra~6.3 totally vibed out this proof, yet it cannot claim
authorship of this note.

Throughout this note, we write $\omega(H)$ for the clique number of a
graph $H$, namely the size of a largest clique in $H$. Using this
notation, we state our main result formally below.

\begin{theorem}[Main Theorem]\label{thm:main}
Assume that no deterministic algorithm decides whether an $n$-vertex graph contains a $k$-clique in time $n^{o(k)}$. Then, for every unbounded computable integer function $g$ satisfying $1 \le g(K) \le K$, no deterministic algorithm running in time $F(K) N^{O(1)}$ can distinguish the following two cases on $N$-vertex graphs $H$:
\[
  \omega(H) = K \qquad\text{versus}\qquad \omega(H) < g(K).
\]
\end{theorem}

As an immediate consequence of Theorem~\ref{thm:main}, no deterministic FPT algorithm can guarantee a clique of size at least $g(K)$ whenever a $K$-clique exists. Indeed, if such an algorithm existed, we could simply verify the size and validity of its output to solve the gap problem in Theorem~\ref{thm:main}. Moreover, for any computable integer approximation ratio $\rho(K) = o(K)$, setting $g(K) = \max\{1, \lfloor K / \rho(K) \rfloor\}$ defines an unbounded computable integer function with $1 \le g(K) \le K$, thereby ruling out every $o(K)$-approximation in FPT time.

To prove Theorem~\ref{thm:main}, we organize our argument into three stages. First, in Section~\ref{sec:recovery}, we design a linear-form storage scheme over $K$ storage locations (which we call \emph{sites}) that enables any sufficiently large set of sites to recover every pair of input coordinates simultaneously. Second, in Section~\ref{sec:gap}, we lift this recovery scheme into a gap-producing reduction from \mcl{} $m$-\cl{} by using low-degree polynomial evaluations over $\mathbb{Q}$ to enforce consistency. Third, in Section~\ref{sec:uniform}, we analyze the resulting running time and combine a family of parameterized procedures into a single uniform algorithm for exact \cl{}, which completes the proof.

\section{Recovering Edges from Two Sites}\label{sec:recovery}

A standard technique in hardness of approximation starts from an instance
with a small initial gap and amplifies it through repetition and
sparsification, which we can derandomize using dispersers. Following this
paradigm, Chalermsook~et~al.~\cite{gap} prove the total
FPT-inapproximability of \cl{} by starting from a $3$-SAT instance with a
constant gap, amplifying that gap, and reducing the resulting instance to
\cl{}. However, this approach breaks down when we start from exact
$k$-\cl{}, because the input carries no initial gap.

To see why, we may view gap amplification intuitively as a sampling test:
we pick a subset of vertices from a purported $k$-clique and check whether
they induce a clique. If the candidate is indeed a $k$-clique, then every
subset passes the test; conversely, if the graph contains no $k/2$-clique,
then any sufficiently large sampled subset contains a non-edge and fails
with high probability. Provided that we sample large enough subsets, this
test cleanly distinguishes graphs containing a $k$-clique from those with
no $k/2$-clique. For exact $k$-\cl{}, however, missing even a single edge
among the $k$ vertices invalidates the candidate solution. Consequently,
direct subset sampling cannot reliably expose that lone missing edge unless
we either inspect all $k$ vertices at once or test nearly every subset,
either of which destroys the size savings of sparsification.

To overcome this obstruction, we must compress the representation of a
candidate $k$-clique into short summaries---much like hash values---while
retaining the ability to decode individual entries locally and verify the
compressed information. Pursuing this idea, prior works on parameterized
$k$-\cl{} inapproximability~\cite{lin21,kk22,cfll25,clz} compress a
purported $k$-clique by storing linear combinations of the $k$ vertex
encodings with varying coefficients. Doing so distributes the same
underlying information across $K$ storage locations, or \emph{sites}. The
central challenge then lies in local decoding: to verify that the encoded
tuple forms a legitimate clique, we must recover pairs of input coordinates
directly from pairs of sites. To achieve this pairwise recovery while
keeping the storage per site small, we exploit the subset-cancellation
identity introduced in coded caching~\cite{cache}.

To formalize this scheme, we fix an integer parameter $b \ge 2$, define $q = b^2$ and $r = q^2 + 1$, and choose any integer $K \ge r$. We consider $K$ sites and $m$ input coordinates indexed by the set
\[
  \coord = [q]^K \times \binom{[q]}{b-1},
  \qquad\text{so that}\qquad
  m = |\coord| = q^K \binom{q}{b-1}.
\]
Accordingly, we write an input vector as $z = (z_{a,R})_{(a,R) \in \coord}$, where the entries may be integers or polynomials. Furthermore, for any index $x \in [K]$ and any symbol $c \in [q]$, we let $a[x \gets c]$ denote the word obtained from $a$ by replacing its $x$th letter with $c$.

Using this notation, we assign to each site $x \in [K]$ a family $\forms_x$ of linear forms evaluated on $z$. Specifically, the family $\forms_x$ consists of two types of entries:
\begin{itemize}
\item First, site $x$ stores every individual coordinate $z_{a,R}$ satisfying $a_x \in R$.
\item Second, for every word $a$ whose letters outside position $x$ are fixed and for every $b$-element subset $B \subseteq [q]$, site $x$ stores the linear sum
\[
  \sum_{c \in B} z_{a[x \gets c],\, B \setminus \{c\}}.
\]
\end{itemize}
Because each site stores only a small subset of coordinates and sums, we can bound the storage fraction $|\forms_x| / m$ directly. Specifically, counting both types of entries yields
\[
  \frac{|\forms_x|}{m}
  = \frac{b-1}{q} + \frac{q^{K-1} \binom{q}{b}}{q^K \binom{q}{b-1}}
  = \frac{b-1}{q} + \frac{q-b+1}{qb}
  < \frac{2}{b}.
\]
Thus, as the parameter $b$ grows, each site stores a vanishing fraction of the $m$ input coordinates. Nevertheless, any sufficiently large collection of sites still recovers every pair of coordinates, as we establish in the following lemma.

\begin{lemma}[Pairwise and Simultaneous Recovery]\label{lem:recovery}
Let $x$ and $y$ be distinct sites in $[K]$.
\begin{enumerate}
\item If a coordinate $(a,R) \in \coord$ satisfies $a_x = a_y$, then sites $x$ and $y$ jointly recover $z_{a,R}$ from $\forms_x$ and $\forms_y$.
\item Consequently, given any two coordinates $(a,R)$ and $(a',R')$ in $\coord$ and any set $S \subseteq [K]$ of $r$ sites, there exist two distinct sites $x$ and $y$ in $S$ that jointly recover both $z_{a,R}$ and $z_{a',R'}$.
\end{enumerate}
\end{lemma}

\begin{proof}
To prove the first claim, suppose that $x \ne y$ and that $a_x = a_y = d$ for some symbol $d \in [q]$. If $d$ belongs to $R$, then site $x$ stores $z_{a,R}$ directly as an individual coordinate, and recovery succeeds immediately. Otherwise, we define the $b$-element set $B = R \cup \{d\}$ and inspect the linear sum stored at site $x$ for the set $B$ and the word $a$ outside position $x$. In this sum, the summand corresponding to $c = d$ is precisely the target coordinate $z_{a,R}$. Meanwhile, for every symbol $c \in B \setminus \{d\}$, the modified word $a[x \gets c]$ retains $d$ in position $y$ (because $y \ne x$), and the reduced set $B \setminus \{c\}$ still contains $d$. Hence, site $y$ stores every unwanted term $z_{a[x \gets c],\, B \setminus \{c\}}$ individually. Subtracting these terms from the sum at site $x$ therefore recovers $z_{a,R}$.

To prove the second claim, consider any two coordinates $(a,R)$ and $(a',R')$ in $\coord$ together with any subset $S \subseteq [K]$ of size $r = q^2 + 1$. Since there are only $q^2$ distinct ordered pairs in $[q]^2$, the pigeonhole principle guarantees two distinct sites $x$ and $y$ in $S$ such that $(a_x, a'_x) = (a_y, a'_y)$. Applying the first claim to both coordinates shows that sites $x$ and $y$ jointly recover $z_{a,R}$ and $z_{a',R'}$. Notice that the chosen pair of sites may depend on the two target coordinates.
\end{proof}

To illustrate the cancellation step in Lemma~\ref{lem:recovery}, Figure~\ref{fig:example} displays a concrete example with $b = 3$, $R = \{2,5\}$, and $a_x = a_y = 7$. Suppressing all word positions other than $x$ and $y$, we see that site $x$ stores a three-term sum whose first term is the target coordinate, whereas site $y$ holds the remaining two terms individually because both of their indexing sets contain $7$.

\begin{figure}[htbp]
\centering
\begin{tabular}{@{}lll@{}}
\toprule
\textbf{Source} & \textbf{Stored Linear Form} & \textbf{Role in Recovery} \\
\midrule
Site $x$ (sum for $B = \{2,5,7\}$) & $z_{(7,7),\{2,5\}} + z_{(2,7),\{5,7\}} + z_{(5,7),\{2,7\}}$ & Contains target $z_{(7,7),\{2,5\}}$ \\
Site $y$ (individual, $7 \in \{5,7\}$) & $z_{(2,7),\{5,7\}}$ & Subtracted to cancel $c = 2$ \\
Site $y$ (individual, $7 \in \{2,7\}$) & $z_{(5,7),\{2,7\}}$ & Subtracted to cancel $c = 5$ \\
\bottomrule
\end{tabular}
\caption{Illustration of the recovery mechanism in Lemma~\ref{lem:recovery} for $b = 3$, $R = \{2,5\}$, and $a_x = a_y = 7$ (suppressing all word coordinates other than $x$ and $y$). Subtracting the two individual entries held by site $y$ from the three-term sum held by site $x$ isolates the target coordinate $z_{(7,7),\{2,5\}}$.}
\label{fig:example}
\end{figure}

\section{Turning Recovery into a Clique Gap}\label{sec:gap}

We now convert the recovery scheme of Section~\ref{sec:recovery} into a gap-producing reduction from \mcl{} $m$-\cl{}. Recall that an instance of \mcl{} $m$-\cl{} consists of a graph $G$ whose vertex set is partitioned into $m$ color classes (each an independent set), and the goal is to decide whether $G$ contains a \emph{multicolored $m$-clique}---a clique selecting one vertex from each color class, which holds if and only if $\omega(G) = m$. Specifically, consider an instance $G$ of \mcl{} $m$-\cl{} whose color classes are indexed by $\coord$ and each contain at most $D \ge 2$ vertices. Our goal is to construct a graph $H$ satisfying the two implications
\[
  \omega(G) = m \implies \omega(H) = K
  \qquad\text{and}\qquad
  \omega(H) \ge r \implies \omega(G) = m.
\]
The main difficulty in achieving this gap is global consistency: without an additional constraint, two different pairs of sites could decode conflicting vertices for the same color class of $G$. To enforce consistency, we adapt the polynomial-evaluation technique of Chen, Laekhanukit, and Zheng~\cite[Lemma~4.4]{clz}, working here over the rational numbers $\mathbb{Q}$.

\paragraph{Vertex encodings.}
First, we set $M = \lceil D^{1/r} \rceil$. Within each color class $i \in \coord$ of $G$, we assign the vertices distinct integers from $0$ to $D - 1$. Next, we represent each integer by its $r$ digits in base $M$ (allowing leading zeros) and treat these digits as the coefficients of a polynomial of degree less than $r$. Accordingly, we write $P_i \in \mathbb{Q}[T]$ for the polynomial encoding the chosen vertex in color class $i$, and we collect these polynomials into the tuple $P = (P_i)_{i \in \coord}$.

\paragraph{Labels in $H$.}
Using these encodings, we associate with each site $x \in [K]$ a group of vertices in $H$, where each vertex is a label making two claims about the tuple $P$.
\begin{enumerate}
\item First, for every linear form $L \in \forms_x$, the label supplies a polynomial $Q_{x,L} \in \mathbb{Q}[T]$ of degree less than $r$ intended to equal $L(P)$, whose coefficients are integers in $[0, b(M-1)]$.
\item Second, the label supplies an evaluation vector $v_x \in \mathbb{Z}^{\coord}$ intended to equal $(P_i(x))_{i \in \coord}$, whose $m$ entries are integers in $[0, (M-1)C]$, where $C = \sum_{j=0}^{r-1} K^j$.
\end{enumerate}
To build the vertex group for site $x$, we enumerate all such candidate labels and retain only those passing the self-test $Q_{x,L}(x) = L(v_x)$ for every $L \in \forms_x$. By construction, we place no edges between vertices belonging to the same site.

\paragraph{Edges in $H$.}
Between distinct sites $x$ and $y$, we join a label at $x$ to a label at $y$ if and only if both of the following tests succeed:
\begin{enumerate}
\item \emph{Evaluation consistency:} We verify both directions of the evaluation identities, namely
\[
  Q_{x,L}(y) = L(v_y) \quad\text{for all } L \in \forms_x,
  \qquad\text{and}\qquad
  Q_{y,L}(x) = L(v_x) \quad\text{for all } L \in \forms_y.
\]
\item \emph{Decoded adjacency:} For every coordinate $i = (a,R) \in \coord$ satisfying $a_x = a_y$, we apply the recovery rule of Lemma~\ref{lem:recovery} to the stored polynomials $Q_{x,L}$ and $Q_{y,L}$, using the smaller site index first. We then require each recovered polynomial to encode an actual vertex in color class $i$ of $G$, and we require all vertices recovered by this pair of sites to be pairwise adjacent in $G$.
\end{enumerate}

Having specified the graph $H$, we now prove that this construction achieves the desired completeness and soundness properties.

\begin{lemma}[Gap-Producing Reduction]\label{lem:gap}
For every instance $G$ of \mcl{} $m$-\cl{} with color classes indexed by $\coord$ and at most $D \ge 2$ vertices per color class, the constructed graph $H$ satisfies $\omega(G) = m \implies \omega(H) = K$ and $\omega(H) \ge r \implies \omega(G) = m$.
\end{lemma}

\begin{proof}
We establish completeness and soundness in turn.

\emph{Completeness.} Suppose that $G$ contains a multicolored $m$-clique (that is, $\omega(G) = m$), which specifies a polynomial $P_i$ for every color class $i \in \coord$. For each site $x \in [K]$, we form the honest label by setting $Q_{x,L} = L(P)$ for all $L \in \forms_x$ and $v_x = (P_i(x))_{i \in \coord}$. Because each $P_i$ has coefficients in $[0, M-1]$ and each linear form in $\forms_x$ sums at most $b$ coordinates, every coefficient of $Q_{x,L}$ lies in $[0, b(M-1)]$, and every entry of $v_x$ lies in $[0, (M-1)C]$. Furthermore, linearity ensures that all self-tests and evaluation-consistency tests pass, while Lemma~\ref{lem:recovery} guarantees that every recovered polynomial equals the corresponding $P_i$. Since the chosen vertices form a clique in $G$, all decoded-adjacency tests also pass, so the $K$ honest labels form a $K$-clique in $H$. Because $H$ has no edges within any site's vertex group, no clique in $H$ can exceed size $K$, and hence $\omega(H) = K$.

\emph{Soundness.} Conversely, suppose that $H$ contains a clique of size at least $r$. We select $r$ vertices from this clique; because no two vertices from the same site are adjacent, these vertices belong to a set $S \subseteq [K]$ of $r$ distinct sites. For each coordinate $i \in \coord$, we interpolate the unique polynomial $P_i \in \mathbb{Q}[T]$ of degree less than $r$ satisfying $P_i(y) = v_y(i)$ for all $y \in S$, and we set $P = (P_i)_{i \in \coord}$. Now consider any site $x \in S$ and any linear form $L \in \forms_x$. Combining the self-test at $x$ with the evaluation-consistency tests along the clique edges incident to $x$ yields
\[
  Q_{x,L}(y) = L(v_y) = L(P)(y)
  \qquad\text{for all } y \in S.
\]
Because both $Q_{x,L}$ and $L(P)$ have degree less than $r$ and agree on the $r$ distinct points of $S$, these two polynomials are identical: $Q_{x,L} = L(P)$. Consequently, whenever any pair of sites in $S$ recovers a coordinate $i \in \coord$, the linear cancellation recovers the exact same polynomial $P_i$. Finally, by the second part of Lemma~\ref{lem:recovery}, every pair of coordinates $i$ and $i'$ in $\coord$ is recovered simultaneously along some edge of the selected clique. That edge verifies both that $P_i$ and $P_{i'}$ encode valid vertices in color classes $i$ and $i'$ of $G$ and that these two vertices are adjacent in $G$. Therefore, the vertices encoded by $P$ form a multicolored $m$-clique in $G$, giving $\omega(G) = m$.
\end{proof}

\section{The Exponent and Uniformity}\label{sec:uniform}

To complete the proof of Theorem~\ref{thm:main}, we bound the size and construction time of the graph $H$, translate an assumed FPT gap algorithm into a faster exact algorithm for fixed $b$, and finally combine all values of $b$ into a single uniform algorithm.

\paragraph{Counting labels and construction time.}
We first bound the number $N$ of vertices in $H$. Each stored polynomial $Q_{x,L}$ has $r$ coefficients with at most $bM$ choices per coefficient, whereas each evaluation vector $v_x$ has $m$ entries with at most $CM$ choices per entry. Using the inequalities $M \le 2 D^{1/r}$ and $|\forms_x| < 2m/b$, we obtain
\begin{align*}
  N &\le K (bM)^{r|\forms_x|} (CM)^m \\
    &\le A(b,K) D^{|\forms_x| + m/r} \\
    &\le A(b,K) D^{(2/b + 1/r)m},
\end{align*}
where $A(b,K)$ is a computable function independent of $D$. Moreover, all self-tests and edge tests perform a number of arithmetic operations bounded solely in terms of $b$ and $K$ on integers of $O_{b,K}(\log D)$ bits; in particular, polynomial interpolation is used only in the soundness proof and never during the construction. Consequently, enumerating all candidate label pairs and executing the tests takes time $A'(b,K) D^{O(m/b)}$, where the constant hidden in the exponent is absolute and independent of $b$ and $K$.

\paragraph{From an FPT gap algorithm to exact \cl{}.}
Suppose for contradiction that a deterministic algorithm running in time $F(K) N^{O(1)}$ solves the gap problem in Theorem~\ref{thm:main}. For any fixed integer $b \ge 2$, we search sequentially for an integer $K$ satisfying $g(K) \ge r = b^4 + 1$. Because $g$ is computable and unbounded, this search always terminates; furthermore, the condition $g(K) \le K$ ensures that $K \ge r$. Setting $m = q^K \binom{q}{b-1}$ as in Section~\ref{sec:recovery}, we combine the construction of Lemma~\ref{lem:gap} with the assumed gap algorithm to decide \mcl{} $m$-\cl{} in time $A_b D^{O(m/b)}$. Indeed, every no-instance of \mcl{} $m$-\cl{} maps to a graph $H$ with $\omega(H) < r \le g(K)$, which the gap algorithm distinguishes from $\omega(H) = K$. Crucially, the constant in the exponent $O(m/b)$ remains independent of $b$ because the polynomial exponent of the FPT algorithm is fixed.

Next, we reduce general $k$-\cl{} on an arbitrary $n$-vertex graph to \mcl{} $m$-\cl{} whenever $m \le k \le n$. To do so, we partition the $k$ positions of the desired clique into $m$ nonempty blocks of size at most $\lceil k/m \rceil$. For each block, we create one color class of $G$ whose vertices are all injective assignments of that block to a clique in the input graph, and we join two assignments in different color classes if their images are disjoint and completely adjacent. By construction, the resulting graph $G$ contains a multicolored $m$-clique if and only if the input graph contains a $k$-clique. Since each color class of $G$ has size at most $D = n^{\lceil k/m \rceil}$, constructing $G$ and running the \mcl{} $m$-\cl{} procedure takes total time
\[
  A'_b n^{O((m/b)\lceil k/m \rceil)}
  \le A'_b n^{O(k/b)}.
\]

\paragraph{One uniform algorithm.}
So far, we have obtained an infinite family of algorithms---one procedure $\mathcal{A}_b$ for each fixed integer $b \ge 2$, running in time $A'_b n^{c k / b}$ for an absolute constant $c$ independent of $b$. However, contradicting the $k$-Clique Hypothesis requires a \emph{single} uniform algorithm running in time $n^{o(k)}$. Notice that we cannot simply pick $b$ as an explicit function of $k$: the leading factor $A'_b$ depends on the overhead $F(K)$ of the assumed FPT gap algorithm, which may grow arbitrarily fast with $b$ (and need not even be computable). Instead, we let all candidate procedures race against one another via round-robin simulation.

Specifically, given $(G,k)$, our uniform algorithm immediately rejects if $k > n$. Otherwise, when $k \le n$, it executes the procedures $\mathcal{A}_2, \mathcal{A}_3, \dots, \mathcal{A}_k$ in round-robin order alongside standard brute-force search, halting and returning the output of whichever subroutine finishes first. Inside each procedure $\mathcal{A}_b$, we first search for the smallest integer $K$ satisfying $g(K) \ge b^4 + 1$, compute $m = q^K \binom{q}{b-1}$, and immediately abort $\mathcal{A}_b$ without outputting an answer if $m > k$. Including brute-force search in the round-robin guarantees that the overall algorithm always terminates with the correct decision even when $k$ is too small for any $\mathcal{A}_b$ to apply. On the other hand, for every fixed integer $b \ge 2$, we have $m \le k$ for all sufficiently large $k$, so $\mathcal{A}_b$ runs to completion and outputs the correct answer. Because round-robin simulation across at most $k$ subroutines incurs at most a factor-$k$ slowdown over the fastest terminating subroutine, the total running time $T(n,k)$ satisfies
\[
  T(n,k) \le k \cdot A'_b n^{c k / b}
\]
for every fixed $b \ge 2$ and all sufficiently large $k$. Taking logarithms, dividing by $k \log n$, and noting that $n \ge k \to \infty$ gives
\[
  \limsup_{k \to \infty}\ \sup_{n \ge k}
  \frac{\log T(n,k)}{k \log n}
  \le \frac{c}{b}.
\]
Since $c$ is independent of $b$, letting $b$ tend to infinity shows that $T(n,k) = n^{o(k)}$, which contradicts the $k$-Clique Hypothesis and completes the proof of Theorem~\ref{thm:main}. \hfill$\square$

\section{Conclusion and Open Problems}

In this note, we have presented a short proof of the total
FPT-inapproximability of $k$-\cl{} under the $k$-Clique Hypothesis.
Establishing the same inapproximability under the minimal assumption
$\mathrm{FPT} \neq \mathrm{W}[1]$, however, remains open. Even so, the
editor believes that LLMs will soon resolve this problem as well---and
perhaps with better writing quality than the editor's own. For that reason,
the editor suggests inventing and developing new theories rather than
merely proving isolated theorems or chasing extremal bounds. After all,
Rodney~G.~Downey and Michael~R.~Fellows earned their lasting renown by
founding the theory of parameterized complexity, not by proving the total
FPT-inapproximability of $k$-\cl{}. Accordingly, seek conceptual
questions: look for open-ended research questions rather than closed ones.

\section*{Acknowledgments}

The editor of this note was partially funded by the Ministry of Education and Science of Bulgaria's support for INSAIT as part of the Bulgarian National Roadmap for Research Infrastructure, and by the European Research Council (ERC) under the European Union's Horizon Europe research and innovation program (ERC Advanced grant agreement 101268062).


\begin{thebibliography}{CCG+17}
%
\bibitem[ABV15]{abv15} A.~Abboud, A.~Backurs, and V.~Vassilevska Williams.
  \emph{If the Current Clique Algorithms Are Optimal, so Is Valiant's Parser}.
  In \emph{Proceedings of the 56th Annual IEEE Symposium on Foundations of
  Computer Science (FOCS 2015)}, pp.~98--117; and \emph{SIAM Journal on
  Computing}, 47(6):2527--2555, 2018, \arx{1504.01431}.
%
\bibitem[CCG+17]{gap} P.~Chalermsook, M.~Cygan, G.~Kortsarz, B.~Laekhanukit,
  P.~Manurangsi, D.~Nanongkai, and L.~Trevisan.
  \emph{From Gap-ETH to FPT-Inapproximability: Clique, Dominating Set, and More}.
  In \emph{Proceedings of the 58th Annual IEEE Symposium on Foundations of
  Computer Science (FOCS 2017)}, pp.~743--754; and \emph{SIAM Journal on
  Computing}, 49(4):772--810, 2020, \arx{1708.04218}, Section~4.
%
\bibitem[CFLL25]{cfll25} Y.~Chen, Y.~Feng, B.~Laekhanukit, and Y.~Liu.
  \emph{Simple Combinatorial Construction of the $k^{o(1)}$-Lower Bound for
  Approximating the Parameterized $k$-Clique}.
  In \emph{Proceedings of the 2025 Symposium on Simplicity in Algorithms
  (SOSA 2025)}, pp.~263--280, SIAM, 2025, \arx{2304.07516}.
%
\bibitem[Cla26]{cla26} Claude (Anthropic).
  \emph{A $2^{o(n)}$ Time Algorithm for 3-SAT}.
  Hexagon preprint, October 2026,
  \href{https://hexagonmath.org/2610.00577v1}{hexagon:2610.00577v1}.
%
\bibitem[CLZ26]{clz} Y.~Chen, B.~Laekhanukit, and Y.~Zheng.
  \emph{Subspace Recovery and Polynomial Inapproximability of Parameterized
  $k$-Clique}. \arx{2612.22155}.
%
\bibitem[DF13]{df13} R.~G.~Downey and M.~R.~Fellows.
  \emph{Fundamentals of Parameterized Complexity}.
  Texts in Computer Science, Springer, London, 2013.
%
\bibitem[Kar72]{karp72} R.~M.~Karp.
  \emph{Reducibility Among Combinatorial Problems}.
  In \emph{Complexity of Computer Computations}, R.~E.~Miller and
  J.~W.~Thatcher (eds.), Plenum Press, New York, 1972, pp.~85--103.
%
\bibitem[KK22]{kk22} Karthik~C.\,S. and S.~Khot.
  \emph{Almost Polynomial Factor Inapproximability for Parameterized
  $k$-Clique}.
  In \emph{Proceedings of the 37th Computational Complexity Conference
  (CCC 2022)}, LIPIcs, Vol.~234, pp.~6:1--6:21, Schloss Dagstuhl--Leibniz-Zentrum
  f\"ur Informatik, 2022, \arx{2112.03983}.
%
\bibitem[Lin21]{lin21} B.~Lin.
  \emph{Constant Approximating $k$-Clique is $\mathrm{W}[1]$-Hard}.
  In \emph{Proceedings of the 53rd Annual ACM SIGACT Symposium on Theory of
  Computing (STOC 2021)}, pp.~1749--1756, ACM, 2021, \arx{2102.04769}.
%
\bibitem[MN14]{cache} M.~A.~Maddah-Ali and U.~Niesen.
  \emph{Fundamental Limits of Caching}.
  \emph{IEEE Transactions on Information Theory}, 60(5):2856--2867, 2014,
  \arx{1209.5807}, Section~V.
%
\bibitem[Ope26]{ope26} OpenAI.
  \emph{The Exponential Time Hypothesis is False}.
  OpenAI Math Release preprint, October 25, 2026,
  \href{https://github.com/openai/math/blob/main/preprints/The-Exponential-Time-Hypothesis-is-False-October-25-2026/paper.pdf}{github.com/openai/math}.
%
\bibitem[VWZ26]{vwz26} V.~Vassilevska Williams and O.~Zamir.
  \emph{The $k$-Clique Hypothesis is Dead, for Good}.
  Preprint, November 2026, \arx{2611.09764}.
\end{thebibliography}
\end{document}